\documentclass[11pt]{article}
\usepackage[T1]{fontenc}
\usepackage{graphicx}
\usepackage{xcolor}
\usepackage{amsmath,amssymb}
\usepackage[colorlinks=true,linkcolor=blue!45!black,citecolor=blue!45!black,urlcolor=blue!45!black]{hyperref}
\hypersetup{pdftitle={Hamiltonian Perturbation Theory for Biaxial Landau-Lifshitz Solitons},pdfauthor={Vladimir Mikhalev}}
\newcommand{\film}[2]{\noindent\textit{#2}\hfill{\small\texttt{#1}}\par\medskip}
\newcommand{\plate}[2]{\par\medskip\noindent\includegraphics[width=\linewidth]{movie-figures/plate-#1.png}\par
  \smallskip\noindent{\small\textit{#2}\par}\medskip}
\usepackage[margin=1in]{geometry}
\allowdisplaybreaks
\newcommand{\F}{\mathcal F}
\newcommand{\Fb}{\overline{\mathcal F}}
\newcommand{\dd}{\mathrm d}
\newcommand{\ii}{\mathrm i}
\DeclareMathOperator{\diag}{diag}
\DeclareMathOperator{\sech}{sech}

\title{Hamiltonian Perturbation Theory for Biaxial Landau--Lifshitz Solitons}
\author{Vladimir Mikhalev}
\date{}
\begin{document}
\maketitle

\begin{abstract}
We derive equations of motion for domain walls and breathers in a biaxial
Landau--Lifshitz ferromagnet subject to magnetic fields and damping.
The Gel'fand--Levitan--Marchenko equation reconstructs the spin from its
scattering data and supplies the derivatives that project the perturbation
onto canonical coordinates and momenta. For one wall we obtain explicit
equations for its position and momentum, including the first-order
correction from a weak magnon packet at a point defect. The phase of the
packet determines whether it changes the wall velocity or the momentum
impulse as the wall crosses the defect. For two walls and for a breather
we evaluate the four canonical rates on the reconstructed two-pole spin.
In a Gaussian barrier experiment the one-pole reduction predicts a reflected
wall position of 28.59 at dimensionless time 42; direct spin evolution
with magnon dressing gives 28.43. The comparison also identifies the
degrees of freedom needed to describe radiation and breather breakup.
\end{abstract}

\section*{Introduction}
In 1991 I obtained the mathematical results on Hamiltonian perturbations
of Landau--Lifshitz solitons that formed the core of my Ph.D. thesis.
They formed the basis of my 1992 manuscript, \textit{Hamiltonian Perturbation Theory for Solitonic Equations}. I also wanted to follow individual
walls and breathers as they encountered a magnetic field or lost energy
through damping. At the time I had no access to a computer powerful enough
to carry out the simulations I had in mind, and I left that part of the
work unpublished.

In the intervening years, spintronics has given these questions a practical
setting. In magnetoresistive random-access memory (MRAM), information is
stored in the relative magnetization of two layers. A memory element must
retain its magnetic state and switch reliably when addressed. Experiments
on magnetic tunnel junctions show how the choice of magnetic anisotropy
affects that balance~\cite{ikeda}. The one-dimensional model studied here
lets us examine how a localized spin configuration responds to an applied
field, a defect, or damping.

In this edition I return to the calculations I had set aside. Present-day
computing power makes it practical to reconstruct a spin profile from its
scattering data and evolve it through an encounter with a defect. I used
AI-assisted programming to implement and check these calculations and to
visualize the evolving spin field. In the reduced calculation I advance
the scattering coordinates and momenta at each time step. The GLM equation supplies the spin
texture needed to calculate their rates. In Section~\ref{sec:films}
I use these equations to follow a wall through capture and reflection,
then compare the collective trajectories with independent spin-lattice
films. The films also show how a bound pair can lose its identity when
a localized field breaks it apart.

\section{The biaxial spin chain}
Let \(\vec S(x,t)\) be the unit spin at position \(x\) along a one-dimensional
ferromagnet. With dimensionless exchange coefficient one, its free evolution is
\begin{equation}\label{eq:ll}
 \vec S_t=\vec S\times(\vec S_{xx}+J\vec S),\qquad
 J=\diag(-4\alpha,-4\beta,0),\qquad \alpha>\beta>0 .
\end{equation}
The \(z\)-axis is the easy axis. A single wall joins the two uniform states
\(-\hat{\mathbf z}\) and \(+\hat{\mathbf z}\); a wall pair can approach the
same state at both ends. We take the spin to approach its limiting states
sufficiently rapidly for the scattering construction. The free energy and
spin Poisson bracket are
\begin{equation}\label{eq:spinH}
 H_0=\frac12\int\bigl(|\vec S_x|^2-\vec S\cdot J\vec S\bigr)\,\dd x,\qquad
 \{S_i(x),S_j(y)\}=\epsilon_{ijk}S_k(x)\delta(x-y).
\end{equation}
Repeated Cartesian indices are summed. The bracket gives
\(\vec S_t=-\vec S\times\delta H_0/\delta\vec S\), fixing the sign of
precession throughout.

Landau and Lifshitz introduced an effective field and damping in their
analysis of ferromagnetic domains~\cite{r13}. Subsequent work treated
wall motion in applied fields and at defects~\cite{r14,r15,r16,r17}.
The inverse scattering construction~\cite{r18,r19,r20} gives the exact spin
profile needed to project a perturbation onto a wall coordinate or a
spin-wave amplitude. This approach draws on Hamiltonian soliton theory
and operator reconstruction~\cite{r3,r8,r9}.
\section{Reconstruction from scattering data}\label{sec:glm}
The two functions \(w_1^2=\lambda^2+\alpha\) and
\(w_2^2=\lambda^2+\beta\) define the spectral surface. A spectral point
includes its sheet. Write \(\Gamma\) for the continuous-spectrum contour
over the real axis, \(a\) and \(b\) for scattering coefficients, and
\(r=b/a\) for the reflection amplitude. A simple discrete zero
\(\lambda_j\) of \(a\) carries norming datum \(b_j\).
For a wall, \(\lambda_j\in[\ii\sqrt\beta,\ii\sqrt\alpha]\) and the residue has a fixed phase. The original convention writes
\(b_j=-\bar b_j\); the real-residue implementation fixes the equivalent
constant phase at the level of \(c_j\). For an off-axis pair the manuscript uses
\(\lambda^+=-\overline{\lambda^-}\), \(b^+=-b^-\), with the sheets paired
as in the scattering reduction~\cite{r19,r20}.

\subsection{The matrix integral equation}
At a fixed time, define \(c_j=-\ii b_j/a'(\lambda_j)\) and
\begin{equation}\label{eq:F}
 F(s)=\sum_j c_j e^{\ii\lambda_j s}\hat\chi(\lambda_j)
 +\int_\Gamma r(\lambda)e^{\ii\lambda s}\hat\chi(\lambda)
     \frac{\dd\lambda}{2\pi}.
\end{equation}
The nonzero entries of the spectral matrix are collected here in row order:
\[
 \hat\chi(\lambda)=
 \begin{pmatrix}
 0&\ii w_2/\lambda^2&-w_1/\lambda^2&0\\
 1/(\ii w_2)&0&0&w_1/\lambda^2\\
 1/w_1&0&0&\ii w_2/\lambda^2\\
 0&-1/w_1&1/(\ii w_2)&0
 \end{pmatrix}.
\]
With \(A=(0,0,0,1)\), solve the Gel'fand--Levitan--Marchenko (GLM)
equation for the row vector \(K=(K_0,K_1,K_2,K_3)\):
\begin{equation}\label{eq:glm}
 K(x,y)+\int_x^\infty K(x,z)F'(z+y)\,\dd z=-A F(x+y),\qquad y\ge x .
\end{equation}
The prime differentiates the spatial argument. Only the diagonal value
of \(K\) is needed to recover the spin. With Pauli matrices \(\sigma_j\)
and the identity \(I_2\), set
\begin{equation}\label{eq:recover}
 \gamma=\sigma_3+\ii K_0(x,x)I_2-\sum_{j=1}^3 K_j(x,x)\sigma_j,\qquad
 \vec S\cdot\vec\sigma=\gamma\sigma_3\gamma^{-1}.
\end{equation}

\subsection{Discrete poles and continuous reflection}
For \(r=0\), substitute
\(K(x,y)=\sum_j C_j(x)e^{\ii\lambda_j(y-x)}\) into \eqref{eq:glm}.
Integrating each exponential gives a finite linear system for the rows
\(C_j\). With \(f_j=c_j e^{2\ii\lambda_j x}\) and
\(\chi_j=\hat\chi(\lambda_j)\), it reads
\begin{equation}\label{eq:poles}
 C_j-f_j\sum_m\frac{\lambda_j}{\lambda_m+\lambda_j}\,C_m\chi_j
       =-f_j A\chi_j,\qquad K(x,x)=\sum_j C_j .
\end{equation}
For clarity, the factor multiplying \(C_m\chi_j\) follows by setting
\(u=z-x\) in the integral. For \(\operatorname{Im}(\lambda_m+\lambda_j)>0\),
\[
 \int_0^\infty \ii\lambda_j e^{\ii(\lambda_m+\lambda_j)u}\,\dd u
 =-\frac{\lambda_j}{\lambda_m+\lambda_j}.
\]
For implementation, stack the columns \(C_m^{\mathsf T}\). The block in
row \(j\), column \(m\) is
\(\delta_{jm} I_4-f_j\lambda_j\chi_j^{\mathsf T}/(\lambda_m+\lambda_j)\);
the right side is \(-f_j(A\chi_j)^{\mathsf T}\).
The ordinary transpose preserves the complex phase of the residue.
This gives the finite-pole specialization of the GLM construction
of Mikhalev~\cite{r19} used in the numerical experiments of Section~\ref{sec:films}.

One imaginary pole generates the wall used in the films. Two such poles
with different relative norming signs produce the spiral and neutral
couples. A symmetry-related off-axis pair generates the breather.

For dressed data write \(F=F_d+F_c\), the discrete sum and contour
integral in \eqref{eq:F}. At fixed \(x\), define
\((T_\nu U)(y)=\int_x^\infty U(z)F_\nu'(z+y)\,\dd z\)
for \(\nu=d,c\), and let \(D=(I+T_d)^{-1}\). Equation \eqref{eq:glm} gives
\[
 K=(I+D T_c)^{-1}Dg,\qquad g(y)=-A F(x+y).
\]
For \(\|D T_c\|<1\), expansion in powers of \(-D T_c\) gives the
Neumann series around the reflectionless solution. The numerical
examples instead discretize the contour and solve the coupled linear
system directly. This form keeps the order of all matrix products explicit.

For completeness, the scattering coefficient in the manuscript's
normalization is given below. Here \(w_{mj}=w_m(\lambda_j)\);
the first product runs over wall poles and the second over representatives
of the off-axis pairs.
\begin{align*}
a(\lambda)
 &=\prod_j\frac{(\lambda-\lambda_j)\sqrt{\alpha-\beta}}
                   {w_1w_{2j}+w_{1j}w_2}
   \prod_k\frac{(\lambda-\lambda_k)(w_2\bar w_{1k}+w_1\bar w_{2k})}
                  {(\lambda-\bar\lambda_k)(w_2w_{1k}+w_1w_{2k})}\\
 &\quad\times\exp\left[-\frac{1}{\pi\ii}\int_\Gamma
   \frac{\ln(1-|b(\mu)|^2)}{\lambda-\mu}
   \left(1+\frac{w_1(\lambda)w_2(\lambda)}{w_1(\mu)w_2(\mu)}\right)\dd\mu\right].
\end{align*}

\section{Hamiltonian perturbations in scattering coordinates}\label{sec:canon}
In the action--angle parametrization~\cite{r21}, each wall contributes
one canonical pair \((p_k,q_k)\). An off-axis pair contributes two,
\((P_k^1,Q_k^1)\) and \((P_k^2,Q_k^2)\). For the positive time phase used in the films, choose a continuous logarithm
on each occupied sheet and set
\begin{gather*}
p_k=-2\arg(w_{1k}+w_{2k}),\qquad
q_k=(2\operatorname{Im}\lambda_k)^{-1}\ln |b_k|,\\
P_k^1+\ii P_k^2=2\ln\frac{w_{1k}-w_{2k}}{w_{1k}+w_{2k}},\qquad
Q_k^1-\ii Q_k^2=(2\lambda_k)^{-1}\ln b_k,
\end{gather*}
For the continuum choose one independent sheet, \(w_1,w_2>0\),
with signed \(-\infty<\lambda<\infty\). Write \(b_{\rm can}\) for the
reflection numerator in the unitary scattering normalization,
\(|a_{\rm can}|^2=1-|b_{\rm can}|^2\). Choose the constant phase of the
complex coordinate so that
\[
 I(\lambda)=|\F(\lambda)|^2
 =\frac{-\ln(1-|b_{\rm can}(\lambda)|^2)}{2\pi w_1w_2},\qquad
 \F=\sqrt I\, b_{\rm can}/|b_{\rm can}|.
\]
At zero reflection set \(\F=0\). The subscript distinguishes this
normalization from a coefficient prescribed directly in the GLM kernel.
Huang et al.~\cite{huang} give the action and Hamiltonian in their
elliptic coordinate \(u\), Eqs.~(5.10), (6.7), and (6.9).
With \(\lambda=\omega_3(u)\), the interval \(0<u<2K\) traverses the real
\(\lambda\) axis once in decreasing order and
\(|\dd\lambda/\dd u|=w_1w_2/\rho\), where \(\rho\) is their spectral scale.
Transforming the action density with this Jacobian gives \(I\) above.

To display the discrete energies compactly, put
\[
 A_k=\alpha+\beta+(\beta-\alpha)\cosh(P_k^1/2)\cos(P_k^2/2),\qquad
 B_k=(\beta-\alpha)\sinh(P_k^1/2)\sin(P_k^2/2) .
\]
Then the same free Hamiltonian as in \eqref{eq:spinH} has the spectral form
\begin{align}
 H_0={}&\int_{-\infty}^{\infty} \omega(\lambda)|\F(\lambda)|^2\,\dd\lambda
  +4\sum_{\rm walls}\sqrt{\beta+(\alpha-\beta)\sin^2(p_k/2)}
  \nonumber\\
 &+4\sum_{\rm pairs}\sqrt{A_k+\sqrt{A_k^2+B_k^2}},
 \qquad \omega(\lambda)=4w_1(\lambda)w_2(\lambda).\label{eq:spectral-energy}
\end{align}
Let \((p_j,q_j)\) now denote any of the discrete canonical pairs.
The independent brackets are
\[
 \{q_j,p_k\}=\delta_{jk},\qquad
 \{\F(\lambda),\Fb(\mu)\}=\ii\delta(\lambda-\mu).
\]
The half-line form of the continuum energy is
\[
 H_{\rm rad}=\int_0^\infty\omega(\lambda)
       [I(\lambda)+I(-\lambda)]\,\dd\lambda .
\]
The dispersion is even. A general incident packet can have unequal actions
in the two directions. Only for an even action density does the sum become
\(2I(\lambda)\). A conjugate image on the other sheet, used to reconstruct a
real spin, contributes no additional independent canonical coordinate.

To check the factor directly, write \(U,V\) for the unitary Fourier
transforms of the two real transverse spin components near \(+\hat{\mathbf z}\).
With \(A=k^2+4\alpha,\ B=k^2+4\beta\), the linearized equations are
\(U_t=BV,\ V_t=-AU\). Put
\[
 \Omega=\sqrt{AB},\qquad c(k)=
 \frac{\sqrt A\,U(k)-\ii\sqrt B\,V(k)}{\sqrt{2\Omega}} .
\]
Then \(c_t=\ii\Omega c\). Fourier reality cancels the mixed term between
\(k\) and \(-k\) in the integrated energy, giving
\(H_2=\int_{\mathbb R}\Omega |c(k)|^2\,\dd k\).
Since \(k=2\lambda\), the canonically normalized linear amplitude per
\(\dd\lambda\) is \(\sqrt2\,c(2\lambda)\) up to a constant phase, and
\(\Omega(2\lambda)=4w_1w_2\).
This fixes the positive phase convention for the evolution below.

The discrete variables have zero brackets with the continuous ones.
For \(H=H_0+\varepsilon H_p\), Hamilton's equations give
\begin{equation}\label{eq:canonicalLL}
 \dot q_j=\partial_{p_j}H,\qquad \dot p_j=-\partial_{q_j}H,\qquad
 \partial_t\F=\ii\omega\F+\ii\varepsilon\,\frac{\delta H_p}{\delta\Fb}.
\end{equation}
With initial time \(t_0\), integration of the last equation gives
\begin{equation}\label{eq:integral}
 \F(\lambda,t)= e^{\ii\omega(t-t_0)}\F(\lambda,t_0)
 +\ii\varepsilon\int_{t_0}^t e^{\ii\omega(t-\tau)}
       \frac{\delta H_p}{\delta\Fb(\lambda)}\bigg|_{\tau}\,\dd\tau .
\end{equation}
Here \(\omega=\omega(\lambda)\). The homogeneous term propagates an
initial magnon dressing. For reflectionless initial data and bounded
forcing on a fixed time interval, the generated amplitude is
\(O(\varepsilon)\). Under smooth dependence on \(\F\), its feedback
through \(\varepsilon H_p\) in the discrete equations starts at
\(O(\varepsilon^2)\).

At leading order, evaluate \(H_p\) on the reconstructed multisoliton
and differentiate with respect to its discrete coordinates. In the
source of \eqref{eq:integral}, the chain rule gives
\[
 \frac{\delta H_p}{\delta\Fb(\lambda)}
 =\int\frac{\delta H_p}{\delta\vec S(x)}
       \cdot\frac{\delta\vec S(x)}{\delta\Fb(\lambda)}\,\dd x .
\]
Substitution of the resulting amplitude back into the reconstruction
gives the next correction to the discrete motion.

\paragraph{Dissipative forcing.}
Represent a nonconservative force by the one-form
\(R=\int\vec r(x)\cdot\delta\vec S(x)\,\dd x\).
For any discrete or continuous coordinate \(v\), let \(R_v\) denote the
coefficient of its variation in this one-form; for example,
\(R_{p_j}=\int\vec r\cdot\partial_{p_j}\vec S\,\dd x\).
Replacing \(\dd H\) by \(\dd H+\eta R\) yields
\begin{equation}\label{eq:dissip}
 \dot q_j=\partial_{p_j}H+\eta R_{p_j},\quad
 \dot p_j=-\partial_{q_j}H-\eta R_{q_j},\quad
 \partial_t\F=\ii\left(\frac{\delta H}{\delta\Fb}+\eta R_{\Fb}\right).
\end{equation}
This construction permits the strength of the Hamiltonian perturbation
and the strength of damping to be varied independently.

\section{Applied magnetic fields and damping}\label{sec:field}
Let \(\vec h\) be a time-independent applied field (uniform or localized) and
assume \(|\vec S|=1\). The Zeeman term \(-\int\vec h\cdot\vec S\,\dd x\)
gives the effective field \(\vec B_{\mathrm{eff}}=\vec S_{xx}+J\vec S+\vec h\).
Equations (19)--(21) of Landau and Lifshitz~\cite{r13} give the
field coupling and phenomenological damping. In the units and
precession convention of \eqref{eq:ll}, the equation becomes
\begin{equation}\label{eq:ll-damped}
\vec S_t=\vec S\times\vec B_{\mathrm{eff}}
 -\eta\,\vec S\times\bigl(\vec S\times\vec B_{\mathrm{eff}}\bigr),
 \qquad \eta>0.
\end{equation}
In the one-form description of
\eqref{eq:dissip}, the coefficient is \(\eta\) and
\[
R=\int(\vec S\times\vec B_{\mathrm{eff}})\cdot\delta\vec S\,\dd x.
\]
The spin Poisson bracket maps a field covector \(\vec r\) to
\(-\vec S\times\vec r\), yielding the damping torque in
\eqref{eq:ll-damped}.

Both torques preserve \(|\vec S|\). On a periodic interval, or with
finite energy and vanishing boundary terms, the energy
\(E=H_0-\int\vec h\cdot\vec S\,\dd x\) satisfies
\[
\frac{\dd E}{\dd t}=-\eta\int|\vec S\times\vec B_{\mathrm{eff}}|^2\,\dd x
\le 0.
\]
For unit spins, the damping torque points along
\(\vec B_{\rm eff}-(\vec S\cdot\vec B_{\rm eff})\vec S\). In a localized
field, the Zeeman energy varies as the wall moves through the defect.
The shape and sign of the field can therefore select a resting position
or reverse the wall velocity. Section~\ref{sec:films} distinguishes
these outcomes by tracking the zeros of \(S_z\).

\subsection{Connection to the sine--Gordon and nonlinear Schrödinger limits}
The LL formulation also yields two useful limiting equations~\cite{r3}.
In the sine--Gordon scaling the spin length is \(R\), and \(\pi\)
denotes a momentum field:
\begin{align*}
S_1&=-\pi/2,\qquad
S_2=\sqrt{R^2-\pi^2/4}\sin\varphi,\qquad
S_3=\sqrt{R^2-\pi^2/4}\cos\varphi,\\
\alpha&=\frac14+\frac{1}{4R^2},\qquad
\beta=\frac{1}{4R^2}.
\end{align*}
Introduce \(X=x/R\) and hold \(X,t\) fixed as \(R\to\infty\).
With \(\rho^2=R^2-\pi^2/4\), the first component of \eqref{eq:ll}
gives \(\pi_t=2R^{-2}(\rho^2\varphi_X)_X-8\beta\rho^2\sin\varphi\cos\varphi\).
For smooth bounded momentum and angular derivatives the limiting equations are
\[
 \pi_t=2\varphi_{XX}-\sin(2\varphi),\qquad
 \varphi_t=\pi/2.
\]
Thus the sine--Gordon field is \(\theta=2\varphi\), with
\(\theta_{XX}-\theta_{tt}=\sin\theta\). For the nonlinear Schrödinger limit, set
\[
S_1+\ii S_2=\sqrt{2\gamma}\,e^{-2\ii t/\gamma}\psi,\qquad
S_3=\sqrt{1-2\gamma|\psi|^2},\qquad \alpha=\beta=\frac{1}{2\gamma}.
\]
As \(\gamma\to0\), \eqref{eq:ll} reduces to
\(\ii\psi_t+\psi_{xx}+2|\psi|^2\psi=0\).

A distributed Josephson junction provides an application of the sine--Gordon
limit~\cite{r5,r7}. An Abrikosov vortex contributes a localized source
\(\varepsilon\delta'(x)\) to
\(\theta_{XX}-\theta_{tt}-\sin\theta\) in the reduced coordinate \(x=X\).
Writing \(a=p_1/16\) and \(b=p_2/16\) for the two scaled breather momenta,
the reduced Hamiltonian takes the form
\[
 H=16\sin a\cosh b+
 \frac{4\varepsilon\tan a\,
 [\cos a\sinh b\cos q_1\cosh q_2-\sin a\cosh b\sin q_1\sinh q_2]}
 {\tan^2a\,\sin^2q_1+\cosh^2q_2}.
\]
The localized coupling makes both angles enter the Hamiltonian and hence
drives the corresponding momenta. The denominator in the perturbing term is given explicitly in Eq.~(8) of Ref.~\cite{r7}.
\section{Canonical trajectories and spin-lattice comparisons}
\label{sec:films}

We evolve the canonical data using the GLM reconstruction. In free
motion the pole momenta are constant and the norming coordinates advance
linearly. A field and damping change their rates through quadratures over
the reconstructed spin. First we derive those quadratures, then integrate
the reduced equations and compare them with the filmed trajectories.

\paragraph{The three prescribed seeds (Film 1).}
A canonical pair is available at each position without assigning discrete
poles to these seeds. Use \(p(x)=S_z(x)\), \(q(x)=\arg(S_x+\ii S_y)\),
and \(d=1-p^2\). Then \(\{q(x),p(y)\}=\delta(x-y)\), and the energy is
\[
 E=\int\left[\frac{p_x^2}{2d}+\frac d2 q_x^2+
  2d(\alpha\cos^2 q+\beta\sin^2 q)-h p\right]\dd x .
\]
Writing \(E_q=\delta E/\delta q,\ E_p=\delta E/\delta p\), all three rows obey
\begin{equation}\label{eq:film-seeds}
 q_t=E_p-\eta E_q/d,\qquad p_t=-E_q-\eta d E_p .
\end{equation}
Set \((\alpha,\beta)=(0.08,0.025)\) and \((h,\eta)=(0.55,0.045)\)
in the perturbed column. The free column uses \(h=\eta=0\).
A positive field alone contributes \(-h\) to \(q_t\) and \(+\eta h d\)
to \(p_t\). At an axial spin the azimuth is undefined; the vector equation
continues regularly there. For the comparison films the complex seed \(q\) used in the frame
construction below is a separate initial-data variable.

\subsection{Motion in canonical scattering coordinates}\label{sec:film-motion}
\paragraph{Field and damping integrals for the pole data (Films 2--5).}
Let \(\vec S\) be the GLM reconstruction at the instantaneous scattering
data. For each coordinate or momentum \(v\), write
\(\vec S_v=\partial_v\vec S\), holding the other scattering data fixed.
Define the generalized force coefficient
\begin{equation}\label{eq:film-force}
 L_v[h,\eta]=\int\left[-h(x)\partial_v S_z+
 \eta\{\vec S\times(\vec S_{xx}+J\vec S+h(x)\hat{\mathbf z})\}
       \cdot\vec S_v\right]\dd x .
\end{equation}
The first term differentiates the Zeeman energy; the second evaluates the
damping one-form on the same tangent. In particular the applied field
enters both terms. For a dressed state the derivative includes the
dependence of the reconstructed profile on the poles at fixed radiation
data. In each equation below \(L_v\) takes the field and damping of the
specified column. The accompanying radiation obeys
\[
 \partial_t\F(\lambda)=\ii\omega(\lambda)\F(\lambda)
             +\ii L_{\Fb(\lambda)}[h,\eta],
\]
where the tangent in \eqref{eq:film-force} is a functional derivative.
These are coupled equations wherever the scattering chart is regular.
Evaluating the tangents only on the reflectionless profiles gives a
collective-coordinate approximation. Radiation can be generated even
in runs starting from zero reflection.

\paragraph{Ballistic drift of an imaginary pole.}
Each imaginary pole contributes one term to the free Hamiltonian. Write this energy as \(W(p)=4\sqrt{\beta+(\alpha-\beta)\sin^2(p/2)}\).
Let \(m=S_z\), \(T=\vec S\times(\vec S_{xx}+J\vec S)\), and
\(C_v=(\vec S\times\hat{\mathbf z})\cdot\vec S_v\).
In the following integrals, all profiles and tangents are evaluated at
\(x,t\) and integration is over \(x\). In the filmed units the equations are
\begin{equation}\label{eq:film-wall}
\begin{aligned}
 \dot q_j={}&v(p_j)-\int h\,m_{p_j}\,\dd x+
        \eta\int(T\cdot\vec S_{p_j}+h C_{p_j})\,\dd x,\\
 \dot p_j={}&\phantom{v(p_j)-{}}\int h\,m_{q_j}\,\dd x-
        \eta\int(T\cdot\vec S_{q_j}+h C_{q_j})\,\dd x,\\
 v(p)={}&W'(p)=0.6\sin p/\sqrt{0.2+0.6\sin^2(p/2)} .
\end{aligned}
\end{equation}
Thus a free pole has \(p_j(t)=p_j(0)\) and
\(q_j(t)=q_j(0)+v(p_j)t\). For each two-wall row take \(j=1,2\) and
differentiate the same two-pole spin in all four integrals. The two sets
of norming data give the spiral and neutral profiles. During a collision
the physical zeros of \(m\) can depart from these ballistic coordinates.
In practice the tangents follow by differentiating the pole system:
if \(M c=d\) denotes its stacked form, solve
\(M c_v=d_v-M_vc\) and differentiate \eqref{eq:recover}.
For dressed data differentiate the coupled reconstruction, retaining the
radiation equation above.

\paragraph{One-pole wall and its scattering by a field.}
For the ascending wall choose its longitudinal zero \(Q\) as coordinate.
Write \(\Delta=\alpha-\beta\),
\(\kappa=2\sqrt{\beta+\Delta\sin^2(p/2)}=2\operatorname{Im}\lambda\),
\(y=x-Q\), and \(\phi=\pi/2+p/2\) modulo \(\pi\). The sign of the residue
chooses the transverse orientation. The reflectionless spin is
\[
 \vec S=(\sech(\kappa y)\cos\phi,\ \sech(\kappa y)\sin\phi,\
                  \tanh(\kappa y)).
\]
In the one-pole GLM convention the transverse right tail has magnitude
\(2|c|\sqrt{\Delta}\,e^{-\kappa x}/|w_1w_2|\). Matching it to the profile
gives \(Q=\kappa^{-1}\ln(|c|\sqrt{\Delta}/|w_1w_2|)\).
The single-wall transmission factor gives
\(|a'|=\sqrt{\Delta}/(2|w_1w_2|)\); hence \(Q=q+\ln(2)/\kappa\).
This momentum-dependent shift preserves \(\{Q,p\}=1\). The filmed
\(0.60\ii\) wall has \(\kappa=1.2\), \(Q(0)\simeq0.893\) for \(c=1\),
and \(v\simeq-0.8844\).

For a static longitudinal field define its two wall averages
\[
 H_n(Q,p)=\int y^n h(Q+y)\sech^2(\kappa y)\,\dd y,\qquad n=0,1.
\]
On this profile \(T=v\vec S_Q\),
\(\int|\vec S_Q|^2\,\dd x=2\kappa\),
\(\int\vec S_Q\cdot\vec S_p\,\dd x=0\), and
\(C_p=-\sech^2(\kappa y)/2,\ C_Q=0\).
Substitution in \eqref{eq:film-wall}, now in the center chart, yields
\[
 \boxed{\ \dot Q=v-\kappa' H_1-\tfrac12\eta H_0,\qquad
          \dot p=-\kappa H_0-2\eta\kappa v\ },\qquad
 \kappa'=\dd\kappa/\dd p=v/2 .
\]
For uniform \(h\) these reduce to
\(\dot Q=v-\eta h/\kappa,\quad\dot p=-2h-2\eta\kappa v\).
For the barrier insert \(h(Q+y)=-1.3e^{-(Q+y)^2/2}\);
its Hamiltonian impulse \(-\kappa H_0\) is positive for the incident
ascending wall. For capture insert \(h(Q+y)=2u e^{-u^2/2}\),
\(u=(Q+y)/1.5\); the impulse changes sign through the field zero.
A turning point obeys \(v=\kappa'H_1+\eta H_0/2\); pinning also requires
\(\dot p=0\). Equivalently the center acceleration is
\(\ddot Q=(\partial_Q f)f+(\partial_p f)g\), where \(f,g\) are the two
boxed right sides. These quadratures describe scattering on the one-wall
manifold. The dressed films include deformations and radiation through
\eqref{eq:film-wall} and \eqref{eq:film-force}.

\subsubsection{Two-soliton equations for the spiral and neutral couples}
\label{sec:two-pq}
Let \(\vec S^{(2)}(x;q_1,q_2,p_1,p_2)\) be the reflectionless GLM spin
reconstructed from the two imaginary poles. Its free Hamiltonian is
\(W(p_1)+W(p_2)\). Write \(v_i=W'(p_i)\) as in \eqref{eq:film-wall}.
At a given point of this four-dimensional phase space the free spin
torque is \(v_1\vec S^{(2)}_{q_1}+v_2\vec S^{(2)}_{q_2}\).
For each \(a\in\{q_1,q_2,p_1,p_2\}\), evaluate the following integrals
on that same spin, with \(m=S^{(2)}_z\):
\[
 Z_a=\int h(x)\,\partial_a m\,\dd x,\qquad
 G_{ai}=\int\partial_a\vec S^{(2)}\cdot\partial_{q_i}\vec S^{(2)}\,\dd x,
 \qquad
 B_a=\int h(x)(\vec S^{(2)}\times\hat{\mathbf z})\cdot
                         \partial_a\vec S^{(2)}\,\dd x .
\]
The four canonical equations advanced for the two-soliton rows are
\begingroup\renewcommand{\theHequation}{two.wall.system}
\begin{equation}\tag{14a}\label{eq:two-pq}
\boxed{\begin{aligned}
 \dot q_1 &= v_1-Z_{p_1}+\eta(v_1G_{p_1 1}+v_2G_{p_1 2}+B_{p_1}),\\
 \dot q_2 &= v_2-Z_{p_2}+\eta(v_1G_{p_2 1}+v_2G_{p_2 2}+B_{p_2}),\\
 \dot p_1 &=     Z_{q_1}-\eta(v_1G_{q_1 1}+v_2G_{q_1 2}+B_{q_1}),\\
 \dot p_2 &=     Z_{q_2}-\eta(v_1G_{q_2 1}+v_2G_{q_2 2}+B_{q_2}).
\end{aligned}}
\end{equation}
\endgroup
Here \(Z_a\) comes from the Zeeman energy. The \(G_{ai}\) terms project
the free torque onto the two-pole tangents, and \(B_a\) is the contribution
of the applied field to damping. In free motion both momenta are constant
and each norming coordinate advances at its own \(v_i\). The observable
wall positions are recovered from the zeros of the common spin profile.

For the filmed poles \(0.52\ii,0.79\ii\), the initial state in the order
\((q_1,q_2,p_1,p_2)\) is approximately
\((-2.8600,2.8727,0.6992,-1.9973)\). Reversing the second residue
changes the GLM spin and its tangents while preserving these four real
initial values. At \(h=1.1,\ \eta=0.58\), evaluating \eqref{eq:two-pq}
gives the following initial rates. For the spiral couple they are
\((1.4793,-0.9784,1.3072,-0.9259)\). For the neutral couple they are
\((1.4659,-0.9602,1.3008,-0.9394)\), in the same order. With magnon dressing, use the full torque in
\eqref{eq:film-force} and evolve the continuous scattering data as well.

\subsubsection{One wall with weak magnon dressing: a closed first-order example}
\label{sec:linear-dress}
Take a weak longitudinal point field \(h(x)=g\delta(x-a)\), set
\(\eta=0\), and use the ascending wall with positive GLM residue.
Its canonical variables are the center coordinate \(Q\) of the bare pole
and its momentum \(p\). The applied energy is simply \(-gS_z(a)\).
This choice removes the spatial force integral; an arbitrary initial
packet still requires one integral over its spectrum. Consider a smooth
packet supported away from zero on the positive real branch, with its
reality partner included. Set \(f(\lambda)=\F(\lambda,0)\).
On fixed time intervals we keep terms of order \(g\) and \(gf\);
the discarded force terms are \(O(g^2)+O(g\|f\|^2)\).
Thus the incoming amplitudes in the force may be propagated freely.

Put \(y=a-Q,\ \nu=\kappa/2,\ U=\sqrt{\alpha-\beta}\cos(p/2)\),
\(V=-\sqrt{\alpha-\beta}\sin(p/2)\); the example uses \(U,V>0\)
and the pole sheet \((w_{1j},w_{2j})=(U,\ii V)\). For real \(\lambda>0\)
define
\[
 n=\sqrt{\pi w_1w_2/2},\quad d=UV/(w_1w_2),\quad
 A_\lambda=\frac{2n(d\nu-\lambda)}{\lambda^2+\nu^2},\qquad
 B_\lambda=\frac{2n(d\lambda+\nu)}{\lambda^2+\nu^2}.
\]
The longitudinal response of the wall to one spectral component is
\[
 K_\lambda(y,p)=\sech(\kappa y)
       [\,\ii A_\lambda+B_\lambda\tanh(\kappa y)\,],\qquad
 {\cal J}[K]=\Re\int_0^\infty\!
       f(\lambda)e^{2\ii\lambda a+\ii\omega(\lambda)t}
       K_\lambda\,\frac{\dd\lambda}{\pi}.
\]
In particular \(S_z(a)=\tanh(\kappa y)+{\cal J}[K]+O(\|f\|^2)\)
in the unforced reconstruction. The factor \(1/\pi\) combines the
packet and its conjugate image. Holding the canonical amplitudes fixed
when differentiating \(-g S_z(a)\) gives
\begingroup\renewcommand{\theHequation}{wall.dressing}
\begin{equation}\tag{14b}\label{eq:linear-dress}
\boxed{\begin{aligned}
 \dot Q &=v(p)-g\{\kappa' y\,\sech^2(\kappa y)+{\cal J}[\partial_p K]\},\\
 \dot p &=-g\{\kappa\,\sech^2(\kappa y)+{\cal J}[\partial_y K]\}.
\end{aligned}}
\end{equation}
\endgroup
Both derivatives act on the displayed elementary function; \(\partial_p\)
holds \(y\) fixed. The exponential uses the fixed defect position \(a\).
Consequently the position derivative acts only on the wall envelope.
In free motion \(p\) is constant and \(\dot Q=v(p)\) even when a weak
packet changes the observed \(S_z=0\) crossing.

\paragraph{Obtaining the response from GLM.}
Use the constant magnon phase for which the right-hand GLM amplitude
obeys \(r=n f/a_0\) to first order, with single-wall transmission
\(a_0=(\lambda-\ii\nu)\sqrt{\alpha-\beta}/(\ii w_1 V+U w_2)\).
Here \(f\) is normalized per \(\dd\lambda\) as in Section~\ref{sec:canon}.
Indeed at the right vacuum the two transverse GLM coefficients per
\(r\,\dd\lambda/(2\pi)\) are \(-2/w_1,-2\ii/w_2\); substitution in
the Fourier normal mode of that section gives \(|r|=n|f|\).
The transmission factor retains the phase of the scattering numerator
when \(p\) varies. A different constant phase rotates \(f\) and its
response oppositely and preserves the real spin.

For an algebraic way to reproduce \(K_\lambda\), write \(z=\ii\nu\),
\(s=UV e^{-\kappa y}/\sqrt{\alpha-\beta}\),
\(R=(I_4-s\chi_z/2)^{-1}\), and \(C=-s A\chi_z R\), where
\(A=(0,0,0,1)\). Add one infinitesimal continuum exponential to the pole
system \eqref{eq:poles}. Per unit weight of this exponential the change
in the diagonal GLM row is
\[
 \delta K_{\rm row}=
 \left[-A+\frac{\lambda C}{z+\lambda}\right]\chi_\lambda
 \left[I_4+\frac{s z}{z+\lambda}\chi_z R\right].
\]
The two factors account for the new spectral row and the induced change
of the original pole row. Substitute this row into \eqref{eq:recover}
and vary the conjugation using
\(\delta(\vec S\cdot\vec\sigma)
=[\delta\gamma\,\gamma^{-1},\vec S\cdot\vec\sigma]\).
Its longitudinal component, multiplied by \(n/a_0\), gives the scalar
\(K_\lambda\) above. No GLM solve remains in \eqref{eq:linear-dress}.

\paragraph{A packet at the center of the filmed wall.}
Take \(\lambda_j=0.60\ii\), \(\lambda_0=0.85\), and observe the instant
\(Q=a\). For a narrow packet define
\(b_{\rm pkt}=\int_0^\infty f(\lambda)
 e^{2\ii\lambda a+\ii\omega(\lambda)t}\,\dd\lambda/\pi\).
Replacing just the smooth response coefficients by their carrier values
gives \(\partial_y K_{\lambda_0}=2.39066\) and
\(\partial_p K_{\lambda_0}=-0.74566\ii\). Hence
\[
 \dot Q\simeq-0.88443-0.74566\,g\,\Im b_{\rm pkt},\qquad
 \dot p\simeq-g(1.20000+2.39066\,\Re b_{\rm pkt}).
\]
At this crossing a real packet amplitude changes the momentum impulse;
shifting its phase by a quarter cycle changes the center velocity.
For a packet of appreciable bandwidth, Eq.~\eqref{eq:linear-dress}
retains the full spectral integral.

\subsubsection{Breather translation and internal phase}
Use \((X,\chi)=(Q^2,Q^1)\), \((P_X,P_\chi)=(P^2,P^1)\) for the off-axis
pair. Translating the profile by \(a\) multiplies its norming factor by
\(e^{-2\ii\lambda a}\); thus \(Q^1-\ii Q^2\) changes by \(-\ii a\).
This identifies \(X\) as the translation coordinate and \(\chi\) as the
translation-invariant internal coordinate. For example, with
\(\lambda=\xi+\ii\nu\), \(\nu>0\), the argument of
\(b e^{2\ii\lambda x}\) at its unit-modulus center is
\(2(\xi^2+\nu^2)\chi/\nu\) modulo \(2\pi\). Hence \(\chi\) is a scaled
phase; reporting it in radians requires the instantaneous pole.
The unforced rates have a short expression in terms of the occupied
pole \(z=\lambda\). Put \(Z=P_\chi+\ii P_X\) and \(g=w_1w_2/z\).
The momentum definition gives \(\dd Z/\dd z=-4z/(w_1w_2)\).
The pair energy in \eqref{eq:spectral-energy} is \(E_b=8\operatorname{Im}z\):
indeed \(2z^2=\Delta\cosh(Z/2)-(\alpha+\beta)\).
Consequently \(\partial_{P_X}E_b=-2\Re g\) and
\(\partial_{P_\chi}E_b=-2\Im g\).
This also follows directly from
\(\partial_t\ln b=4\ii w_1w_2\) at fixed pole.
With the same spin tangents as in \eqref{eq:film-wall}, the four rates are
\begin{equation}\label{eq:film-breather}
\begin{aligned}
 \dot X     &=-2\Re g-\int h\,m_{P_X}\,\dd x
              +\eta\int(T\cdot\vec S_{P_X}+h C_{P_X})\,\dd x,\\
 \dot P_X   &=\int h\,m_X\,\dd x
              -\eta\int(T\cdot\vec S_X+h C_X)\,\dd x,\\
 \dot\chi   &=-2\Im g-\int h\,m_{P_\chi}\,\dd x
              +\eta\int(T\cdot\vec S_{P_\chi}+h C_{P_\chi})\,\dd x,\\
 \dot P_\chi&=\int h\,m_\chi\,\dd x
              -\eta\int(T\cdot\vec S_\chi+h C_\chi)\,\dd x .
\end{aligned}
\end{equation}
For the filmed \(z=0.24+0.58\ii\), the ballistic rates are
\(\dot X=-1.31740,\ \dot\chi=0.01297\); both momenta are constant.
On the bare pair \(T=(-2\Re g)\vec S_X+(-2\Im g)\vec S_\chi\);
its damping integrals therefore require only spin tangents.
Translation of the bare pair gives \(m_X=-m_x\), so its Hamiltonian
momentum force vanishes for uniform \(h\) (the end spins agree).
For localized \(h\) it becomes \(\int h'(x)(m-1)\,\dd x\).
The internal phase still samples \(m_\chi\). In a dressed calculation,
moving the pole relative to a fixed packet translates only part of the
spin texture; the full tangents in \eqref{eq:film-breather} apply.

\paragraph{Uniform field and the three localized fields.}
In Films~2--4 use \(L_v[1.1,0.58]\) in the field column and
\(L_v[0,0]=0\) in the free column. Film~2 starts with zero reflection,
Film~3 with the broad-band dressing, and the added wall in Film~4 with
the speed-matched packet. Film~5 uses the following substitutions,
including damping in each control:
\begin{center}\small
\begin{tabular}{llll}
Scene & Canonical equations & Defect column \(L_v[h,\eta]\) & Control\\ \hline
Capture & wall \eqref{eq:film-wall} & \(h=2u e^{-u^2/2},\ u=x/1.5,\ \eta=0.10\) & \(L_v[0,0.10]\)\\
Reflection & wall \eqref{eq:film-wall} & \(h=-1.3e^{-x^2/2},\ \eta=0.006\) & \(L_v[0,0.006]\)\\
Breakup & breather \eqref{eq:film-breather} & \(h=-u e^{-u^2/2},\ u=x/1.2,\ \eta=0.03\) & \(L_v[0,0.03]\)
\end{tabular}
\end{center}
The breakup equations in the table describe the incident dressed pair.
Once the two walls separate, the recorded observables are their two
longitudinal crossings. A two-wall scattering description would use
\eqref{eq:film-wall} with two imaginary poles and the residual radiation;
establishing that outgoing pole content requires a fresh scattering
analysis of the evolved spin. The film measures the crossings directly.

\subsection{Trajectories computed in scattering coordinates}
\begin{figure}[ht]
\centering\includegraphics[width=.96\linewidth]{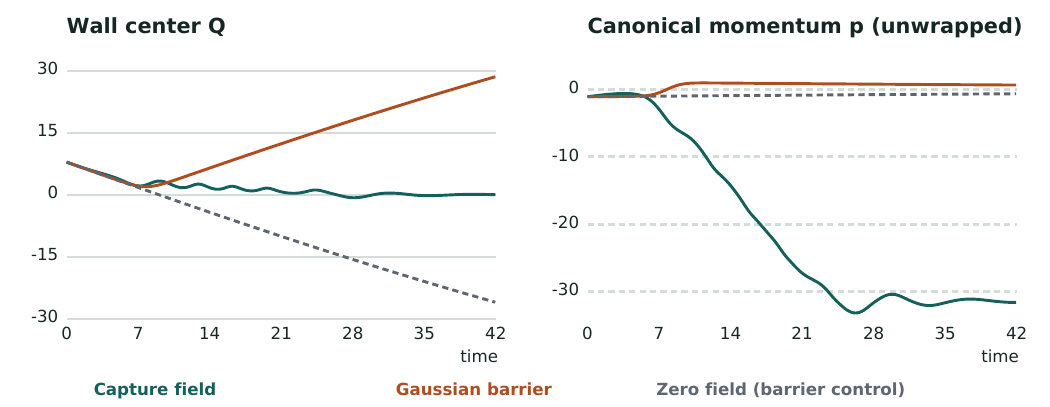}
\caption{One-pole trajectories in the localized fields. The barrier
reverses the wall velocity, while the zero-field control continues left.
In the capture field the wall oscillates near the origin as its transverse
azimuth rotates. The right panel retains the continuous branch of \(p\).}
\label{fig:canonical-wall}
\end{figure}

\film{canonical.mp4}{Canonical trajectories: spin reconstructed from the evolving poles}
The left column of this film follows capture, reflection and the barrier
control over \(0\le t\le42\). The right column resolves the initial
response of the two couples and the breather over \(0\le t\le0.30\).
The readouts are the integrated coordinates and momenta; the arrows
are reconstructed from them at each frame.
For an isolated wall we advance \((Q,p)\) with the two wall averages
above. Figure~\ref{fig:canonical-wall} starts from the bare GLM wall with
\(Q(0)=7.89281,\ p(0)=-1.08528\). The capture field, barrier and control
use the parameters in the table. Each step advances two real numbers.
The spin at any subsequent time follows from the one-pole profile.

At \(t=42\) the canonical centers are \(+0.019\) for capture, \(+28.588\)
for reflection, and \(-26.034\) for the barrier control. The dressed films give \(0,\ +28.43,\ -26.03\).
This compares the bare reduction with a calculation that includes both
deformation and a magnon packet. For the uniform-field wall, launched at
\(Q=0.89281\), the same reduction gives \(Q(12)=-9.159\) and unwrapped
\(p(12)=-20.728\).

For two poles we reconstruct \(\vec S\) at each Runge--Kutta stage and
use the free drift to evaluate \(T=\sum_j v_j\vec S_{q_j}\), with
the translation and phase drifts of \eqref{eq:film-breather} for the
breather. For the spiral and neutral couples we integrate \eqref{eq:two-pq}. The following increments result from advancing four canonical
variables in \(h=1.1,\ \eta=0.58\) from the Film~2 data to \(t=0.30\).
The breather entries are ordered \(X,\chi,P_X,P_\chi\).
\begin{center}\small
\begin{tabular}{lrrrr}
 & \(\Delta q_1\)&\(\Delta q_2\)&\(\Delta p_1\)&\(\Delta p_2\)\\ \hline
Spiral couple & 0.49430 & -0.30001 & 0.34130 & -0.30889\\
Neutral couple & 0.49065 & -0.29463 & 0.33960 & -0.31352\\
Breather & -1.25074 & -0.03728 & 1.32405 & -0.92211
\end{tabular}
\end{center}
These short-time examples keep the reflection coefficient zero during
the integration. The four rates change as the GLM profile changes.
We evaluated the two-pole integrals on \([-10,11]\) with centered
coordinate differences of \(2\times10^{-5}\). Halving both the
Runge--Kutta step from \(0.05\) and the spatial quadrature spacing from
\(0.10\) changes the four terminal coordinates by less than \(10^{-4}\)
for each row. The companion calculation also evaluates
\(\int\vec S\cdot(\vec S_a\times\vec S_b)\,\dd x\) to check the
canonical signs against the reconstructed spin.

With nonzero initial reflection the free reconstruction propagates
each pole residue and each amplitude on its own sheet. Under forcing,
a self-consistent dressed trajectory requires time evolution of the
continuous data along with the discrete equations. The damped dressed
films below provide spin-field comparisons; the finite-pole calculations
above predict only the motion retained by their chosen coordinates.

\subsection{Spin-lattice comparison films}
All quantities are dimensionless. Writing the applied field as \(h(x)\hat{\mathbf z}\), the five comparison films integrate
\[
 \vec B=\vec S_{xx}+J\vec S+h(x)\hat{\mathbf z},\qquad
 \vec S_t=\vec S\times\vec B-\eta\vec S\times(\vec S\times\vec B),
 \qquad J=\diag(-4\alpha,-4\beta,0).
\]
For a static field and fixed end spins, the continuum energy obeys
\[
 E=\int\left[\tfrac12|\vec S_x|^2-\tfrac12\vec S\cdot J\vec S-h(x)S_z\right]\dd x,
 \qquad \dot E=-\eta\int |\vec S\times\vec B|^2\,\dd x .
\]
A field-dependent additive constant can set the energy of the aligned background to zero. Free evolution below means \(h=\eta=0\), with the biaxial anisotropy retained. In the defect experiments the two columns have identical damping.

\paragraph{Reading the lattice.} Each arrow is a projection of the three-component spin at a fixed site. The three rows of sites repeat the same texture at different transverse positions: \(\vec S=\vec S(x,t)\). Blue denotes \(S_z=+1\), and gold denotes \(S_z=-1\). A sign change in \(S_z\) locates a wall center. Linear interpolation between sites gives its position, and \(\arg(S_x+\ii S_y)\) there gives its azimuth. For a breather the reported tilt is \(\max_x\arccos S_z(x,t)\).

\paragraph{Numerical evolution.} The calculations use a centered five-point approximation to \(\partial_x^2\), fourth-order Runge--Kutta time stepping, and normalization of each spin after each full step. Two end sites at each boundary are held fixed. The spatial interval and resolution are given with each experiment. Display sampling is coarser than the solver grid. In particular, weak radiation can leave the illustrated window while it remains inside the computational domain.

\clearpage
\subsection{Biaxial evolution of prescribed localized seeds}
\film{film-1.mp4}{Film 1. Three initial spin textures}

The canonical field equations are \eqref{eq:film-seeds}. This preliminary experiment uses \((\alpha,\beta)=(0.08,0.025)\), hence \(J=\diag(-0.32,-0.10,0)\). The free and perturbed columns start from identical profiles. The latter uses \(h=0.55\) and \(\eta=0.045\); the interval is \([-29,29]\), with \(\Delta x\simeq0.055\) and \(0\leq t\leq10.8\).

The three initial textures are specified by a spatial frame. With \(\vec e_2=\vec S\times\vec e_1\), the frame starts from \((\vec S,\vec e_1,\vec e_2)=(\hat{\mathbf z},\hat{\mathbf x},\hat{\mathbf y})\) at the left boundary and obeys \(\vec S_x=2\Re(q)\vec e_1+2\Im(q)\vec e_2\), with the transverse vectors parallel transported. The traveling seed uses \(q=1.06\sech[1.06(x+5)]e^{0.50\ii x}\). The two-pulse seed uses two dressing steps with spectral parameters \(-0.52+0.50\ii\) and \(0.44+0.43\ii\), centers \(-5.0,4.9\), and relative phase \(0.65\). The oscillatory seed uses \(q=1.30\sech[0.65(x+3)]e^{0.30\ii x}\). These labels describe the initial data. The discrete biaxial wall and breather scattering data are introduced in Film~2.

\plate{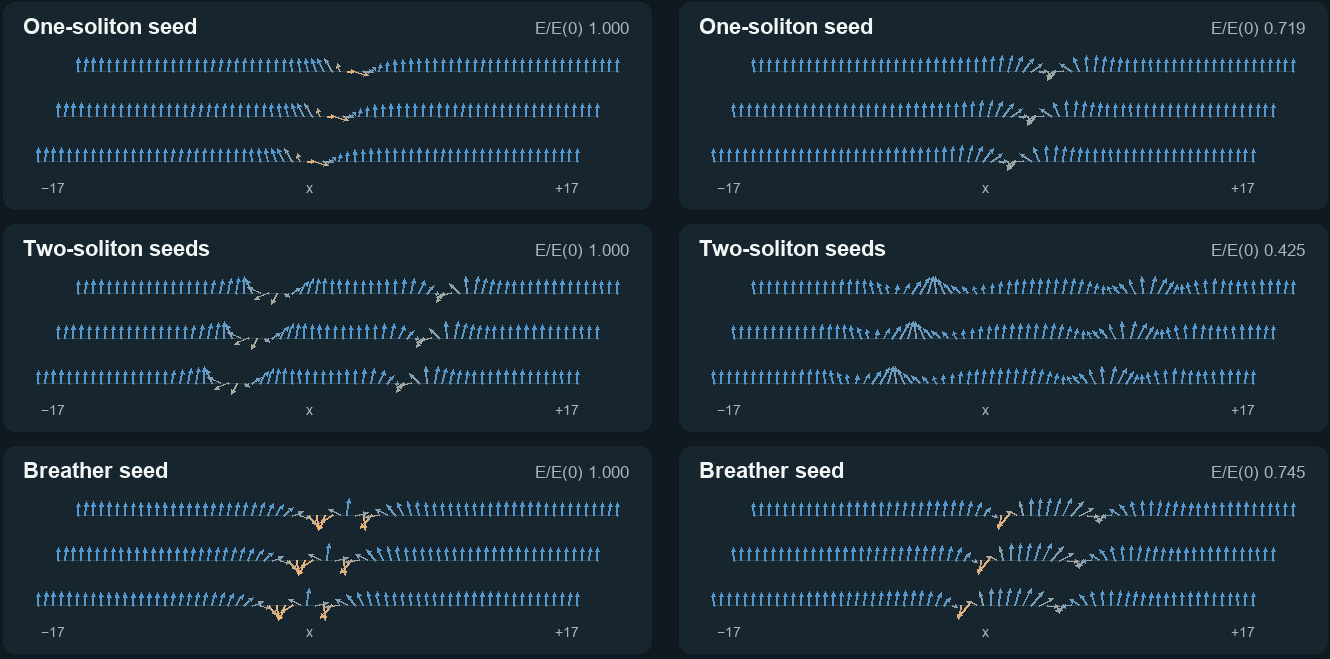}{At \(t=5.42\), the moving, colliding, and oscillatory seeds show different responses to the field and damping. Free evolution is on the left.}
By \(t=10.8\), the three damped profiles retain approximately \(38\%\), \(16\%\), and \(54\%\) of their respective initial energies, using the aligned state as reference. The free discrete energy drift stays below \(2\times10^{-12}\) in relative magnitude.

\clearpage
\subsection{Reflectionless walls, wall couples, and the breather}
\film{film-2.mp4}{Film 2. Discrete eigenvalues and wall orientation}

The single wall obeys \eqref{eq:film-wall}, the spiral and neutral couples obey the four equations \eqref{eq:two-pq}, and the breather obeys \eqref{eq:film-breather}. Here and in the remaining films, \((\alpha,\beta)=(0.8,0.2)\) and \(J=\diag(-3.2,-0.8,0)\). With zero continuous reflection, the GLM kernel contains only its discrete exponentials. Substitution into the integral equation reduces reconstruction to a finite linear system for their spin-matrix amplitudes. Conjugation of \(\sigma_3\) by \(\gamma\) in \eqref{eq:recover} yields the spin. Films~2 and 3 evolve these initial spins on \([-29,29]\) with \(\Delta x\simeq0.09\) through \(t=12\). The right column uses \(h=1.1,\ \eta=0.58\).

\begin{center}\small
\begin{tabular}{lll}
Texture & Discrete eigenvalues & Choice of data\\\hline
Wall & \(0.60\ii\) & \(-\hat{\mathbf z}\) on left, \(+\hat{\mathbf z}\) on right\\
Spiral couple & \(0.52\ii,\ 0.79\ii\) & Opposed transverse orientations\\
Neutral couple & \(0.52\ii,\ 0.79\ii\) & Second residue reversed\\
Breather & \(\pm0.24+0.58\ii\) & \(\lambda_+=-\bar\lambda_-\)\\
\end{tabular}\end{center}
The two-wall exponential factors are centered at \(-3\) and \(+3\). Reversing one residue rotates the second wall's initial azimuth by approximately \(180^\circ\). Both pairs bound a reversed domain and approach \(+\hat{\mathbf z}\) at both ends. The off-axis pair forms a traveling, internally oscillating bound state.

\plate{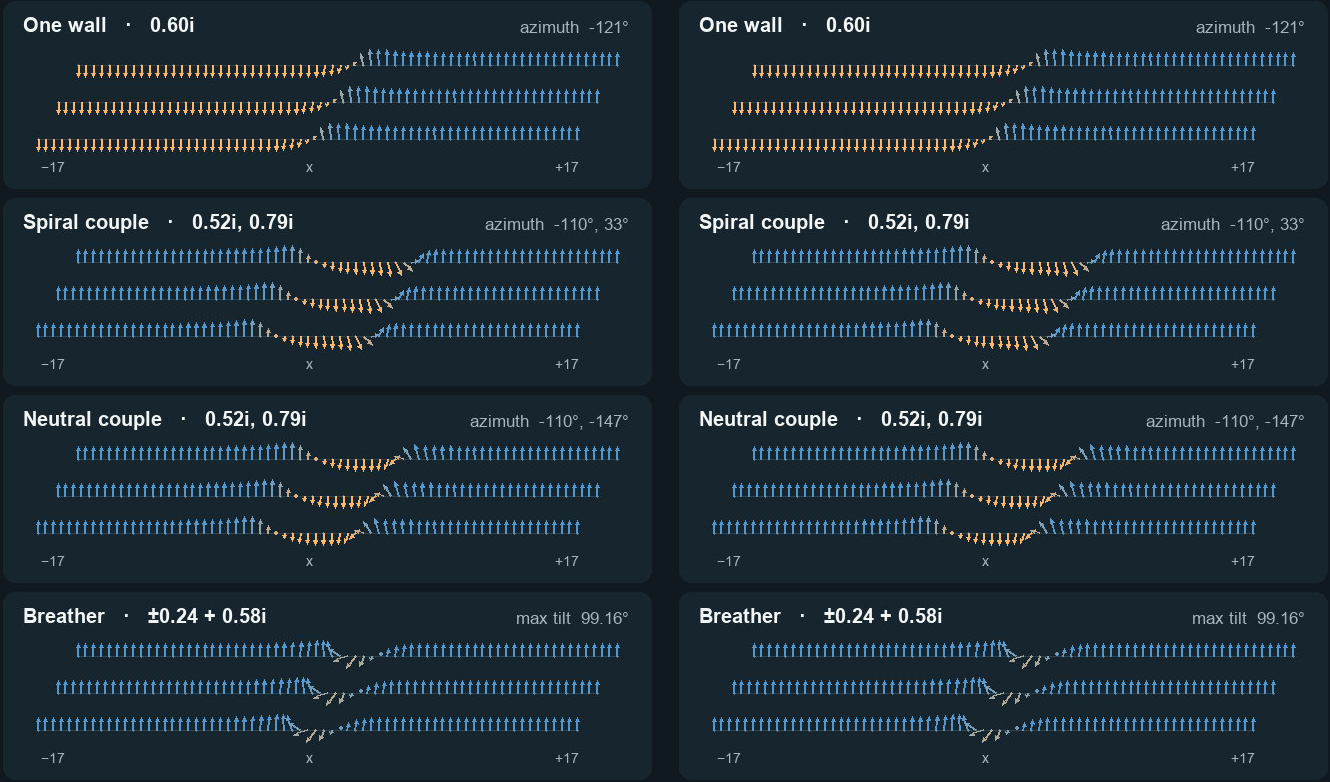}{At \(t=0\), the second wall has azimuth \(33^\circ\) in the spiral couple and \(-147^\circ\) in the neutral couple. The single wall reverses the longitudinal background.}
The free-wall speed magnitude is about \(0.884\); the free breather travels at about \(1.31\). In the damped breather run the maximum initial tilt is \(99.16^\circ\). At \(t=12\), \(\max_x|\vec S-\hat{\mathbf z}|<2\times10^{-10}\). At \(t\simeq1\) the numerical free evolutions agree with direct pole reconstruction on \(|x|<6\) to within \(7\times10^{-5}\) in each spin component.

\clearpage
\subsection{Dressing the discrete states with a magnon packet}
\film{film-3.mp4}{Film 3. Discrete poles with continuous reflection}

Use \eqref{eq:film-wall} and \eqref{eq:film-breather} with the dressed tangents in \eqref{eq:film-force}. For each pole configuration of Film~2, the initial GLM kernel now includes both the pole terms and the integral in \eqref{eq:F}. On the packet branch the specified reflection amplitude is
\[
 r(\lambda)=\frac{b(\lambda)}{a(\lambda)}
 =0.38\left(\frac{\lambda}{0.85}\right)^2
 \exp\!\left[-\frac{(\lambda-0.85)^2}{2(0.14)^2}-8\ii\lambda\right].
\]
The conjugate partner on the reflected branch enforces the spin reality condition. Thus the canonical magnon amplitude \(\F\) in Section~\ref{sec:canon} is nonzero. The Gaussian factor sets the spectral width, and the phase translates the packet. The calculation solves the coupled pole and continuum equations for the initial spin before evolving it with the same field, damping, and discrete eigenvalues as in Film~2.

\plate{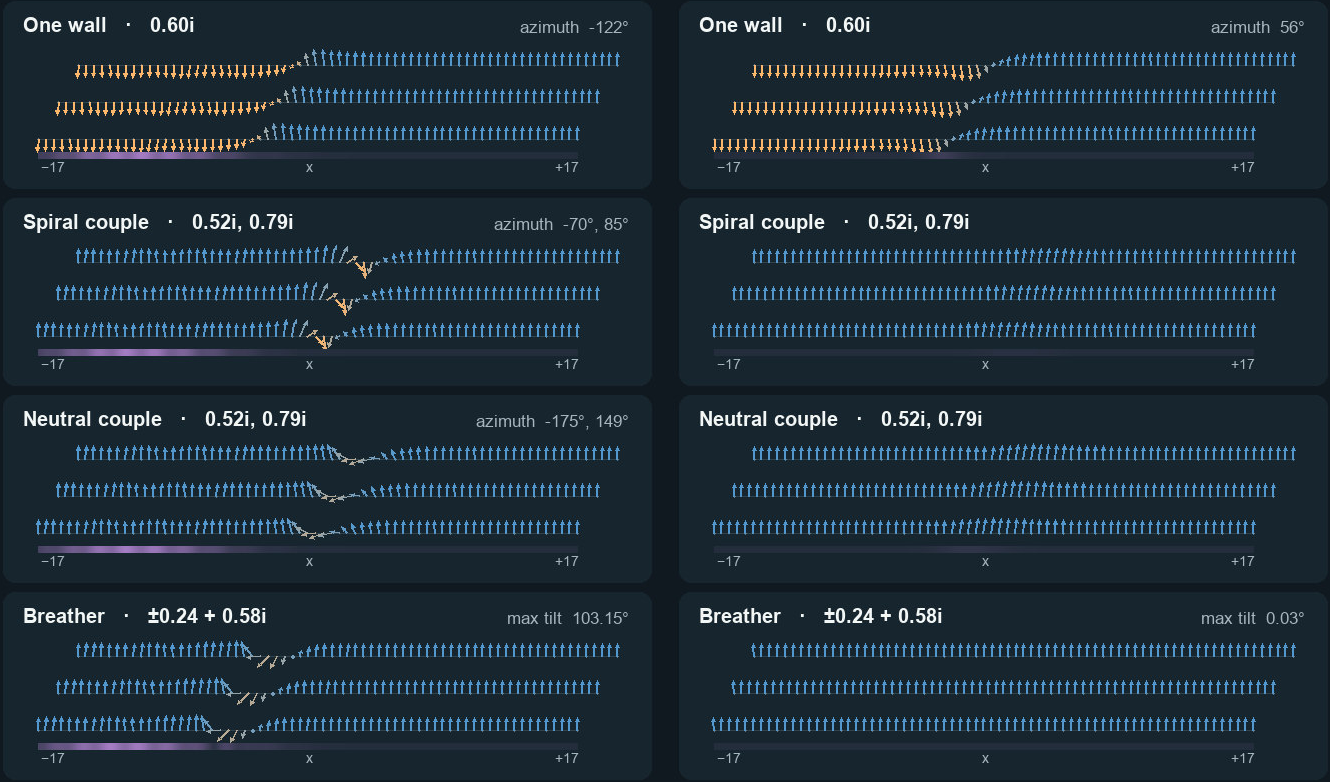}{Dressed spins at \(t=4.01\). In each violet strip the brightness represents the local angular separation from the corresponding undressed trajectory, saturating at \(6^\circ\).}
For unit spins the angular separation is \(2\arcsin(|\vec S_{\rm dressed}-\vec S_{\rm bare}|/2)\). It detects radiation and shifts in the wall position or azimuth. In the free breather run the strongest difference moves from \(x\simeq5\) at launch to \(x\simeq-12\) by \(t=4\). It reaches the finite left boundary near \(t=8\), producing a late-time reflection. In the damped run the maximum difference falls from roughly \(4.7^\circ\) to \(0.03^\circ\) by \(t=2\). The entire dressed breather then relaxes toward the aligned state.

\clearpage
\subsection{Matching the packet speed to the wall speed}
\film{film-4.mp4}{Film 4. A narrow packet alongside a traveling wall}

The fifth row uses the one-wall equations \eqref{eq:film-wall} with the dressed force \eqref{eq:film-force}. It adds a slower packet to the \(0.60\ii\) wall. Linearization about \(+\hat{\mathbf z}\) gives \(\omega(k)=\sqrt{(k^2+4\alpha)(k^2+4\beta)}\), with \(k=2\lambda\). On the left-moving branch its signed group velocity is \(-\dd\omega/\dd k\). The canonical frequency derived in Section~\ref{sec:canon} equals the physical frequency at \(k=2\lambda\). Matching the signed group velocity to the wall speed \(-0.88443\) gives \(k_0=0.36565\) and \(\lambda_0=0.18283\). The carrier in Film~3 instead gives a speed magnitude of about \(3.51\).

The new GLM data use \(r(\lambda)=0.85\exp[-(\lambda-\lambda_0)^2/(2\sigma^2)-124\ii\lambda]\), \(\sigma=0.02\), with the reflected partner. The narrower bandwidth yields a broad spatial packet. The phase offset places it to the right of the wall so both positions can be measured independently. The solver uses \([-40,154]\), \(\Delta x\simeq0.14\); the film shows \([-20,112]\) for this row. Field and damping are as in Film~2.

\plate{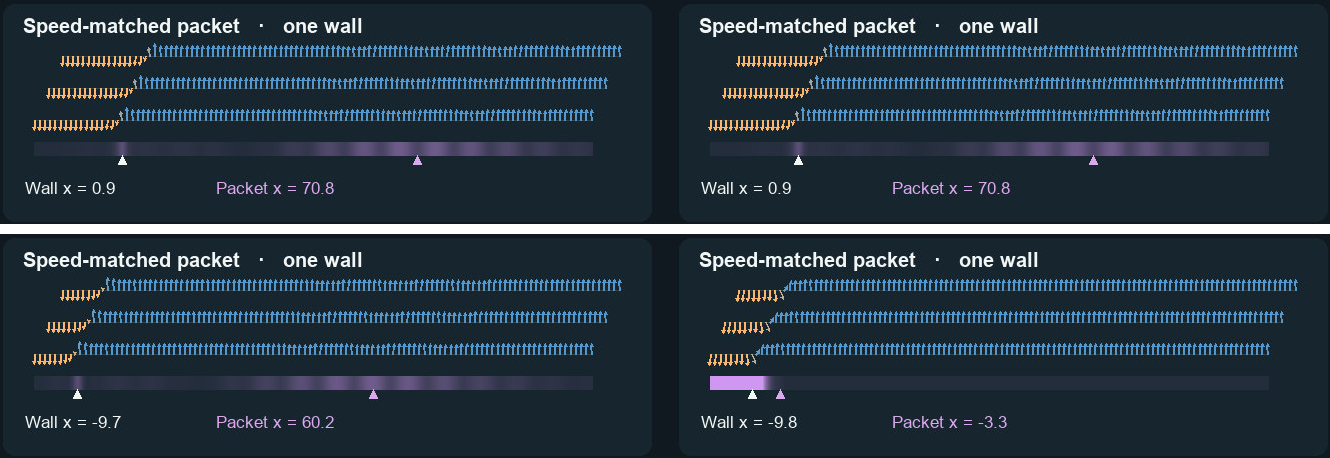}{The speed-matched row at \(t=0\) (top) and \(t=12\) (bottom). The white marker follows the wall. The violet marker follows the magnon packet while it is detectable.}
The packet coordinate is the centroid of \(|\vec S_{\rm dressed}-\vec S_{\rm bare}|^2\) over \(x>x_{\rm wall}+6\). In the free run the wall moves from \(0.86\) to \(-9.75\) and the centroid from \(70.83\) to \(60.20\). Their separation changes by about \(0.02\) over the run. This measures velocity matching over a finite interval; a finite-bandwidth packet can still spread. In the perturbed run the packet attenuates and the wall evolves under the field. Tracking ceases when the maximum spin difference in the packet region drops below \(10^{-3}\).

\clearpage
\subsection{Localized fields: capture, reflection, and breakup}
\film{film-5.mp4}{Film 5, scene 1. Capture of a dressed wall}

The three scenes start with the dressed data of Film~3 translated by \(+7\) along \(x\). The incident wall has eigenvalue \(0.60\ii\); the incident breather has the pair \(\pm0.24+0.58\ii\). Each scene compares a localized field along \(z\) with a control evolved from the same spin profile at the same damping. The uniform field is zero. The box is approximately \([-90,90]\), the displayed runs use \(\Delta x=0.12\), and \(t\) runs from 0 to 42. A second calculation with \(\Delta x=0.16\) checks the final crossing positions.

For capture, use \eqref{eq:film-wall} and set \(h_z(x)=2u e^{-u^2/2}\), \(u=x/1.5\), and \(\eta=0.10\). The preferred longitudinal orientation changes across the origin and matches the two domains of the incident wall. The wall moves left from \(x=7.89\), crosses near the field zero, and oscillates with decreasing amplitude. At \(t=21\) it is at \(x\simeq-0.02\); by \(t=42\) it is pinned near zero. In the control, damping also slows the wall, but it settles near \(x=2.48\). The spatially selected resting position identifies capture by the defect.

\plate{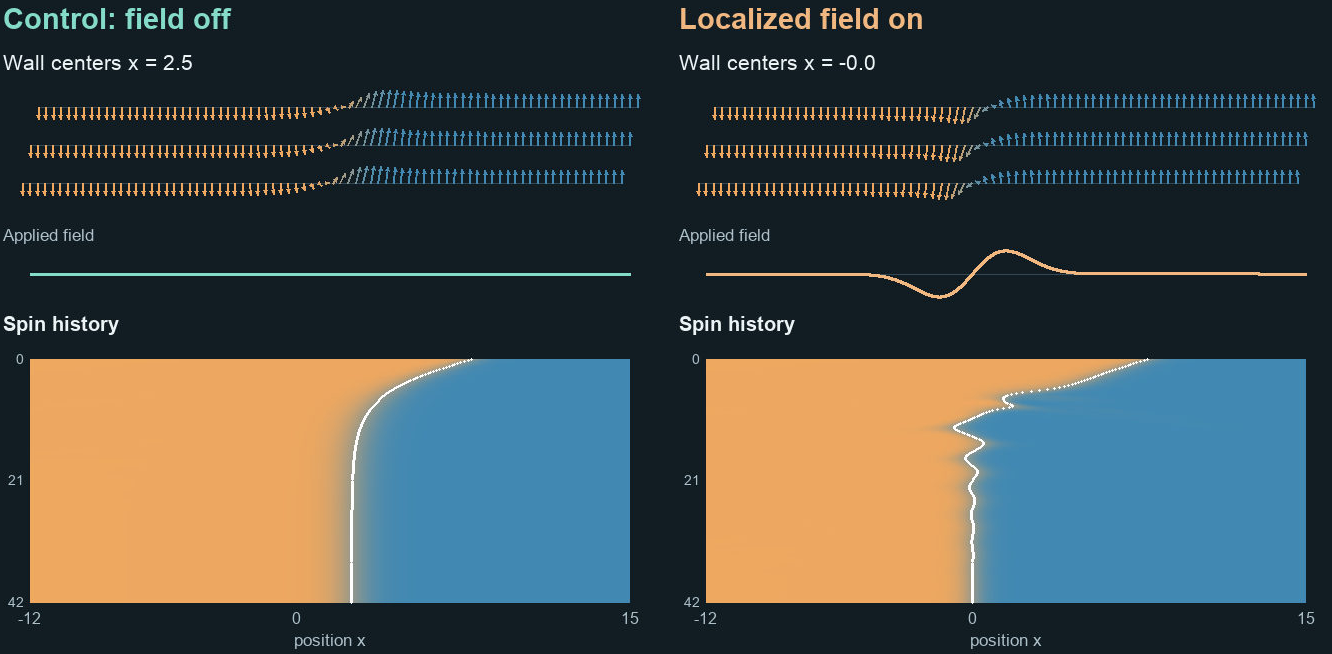}{Capture at \(t=42\). The middle trace gives the applied field profile. In the history below it, time increases downward and a white curve follows the wall center.}
The histories retain the passage from translational motion to localized oscillation even when the final arrows are almost stationary.

\clearpage
\subsection*{Reflection of a dressed wall}
\film{film-5.mp4}{Film 5, scene 2. Reflection from a Gaussian field}

In the second scene \eqref{eq:film-wall} applies with the barrier force from \eqref{eq:film-force}. The field has a single sign:
\[
 h_z(x)=-1.3\exp(-x^2/2),\qquad \eta=0.006 .
\]
The negative field favors the \(-\hat{\mathbf z}\) domain near the origin. As the wall moves left, it would replace this favored domain with \(+\hat{\mathbf z}\), increasing the local Zeeman energy. The defect therefore presents a barrier to the incoming wall. Weak damping allows its outgoing motion to remain visible through the end of the run.

\plate{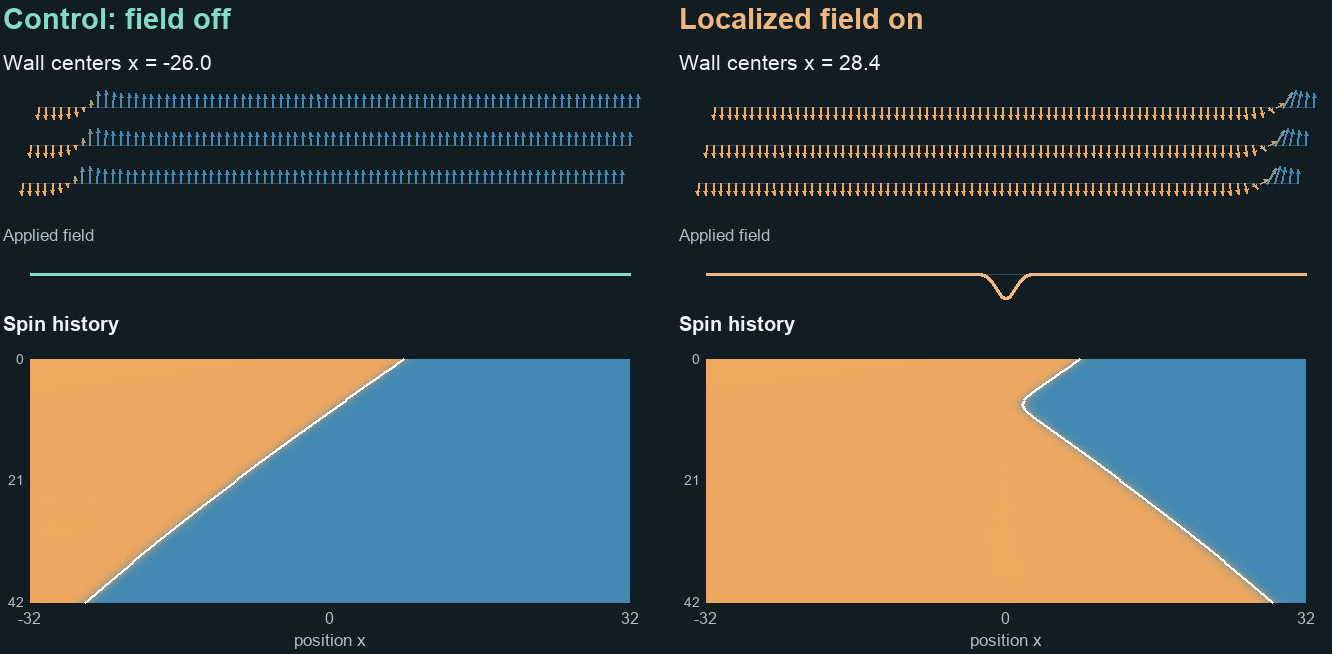}{At \(t=42\) the incident wall has passed to the left in the control. With the barrier present its track turns back toward the right.}
At \(t=7\) the wall centers are still close: \(x=1.75\) in the control and \(x=2.02\) at the barrier. At \(t=14\) the control center has reached \(-4.24\), while the reflected wall is already at \(+6.40\). Their final positions are \(-26.03\) and \(+28.43\), respectively. The reversal is a change in the direction of the same wall. Both trajectories retain a single transition between the end spins.

\clearpage
\subsection*{Breakup of a dressed breather}
\film{film-5.mp4}{Film 5, scene 3. An escaping wall and a pinned remnant}

The incident center and phase obey \eqref{eq:film-breather}. The third scene changes the sign pattern of the localized field and uses intermediate damping:
\[
 h_z(x)=-u e^{-u^2/2},\qquad u=x/1.2,\qquad \eta=0.03 .
\]
The incident breather carries the faster magnon packet of Film~3. It approaches from the right with \(+\hat{\mathbf z}\) at both ends. After the collision, a reversed domain opens between two wall centers. At \(t=7\) they are at \(-0.31\) and \(+2.80\); at \(t=21\) they are at \(-0.14\) and \(+10.89\).

\plate{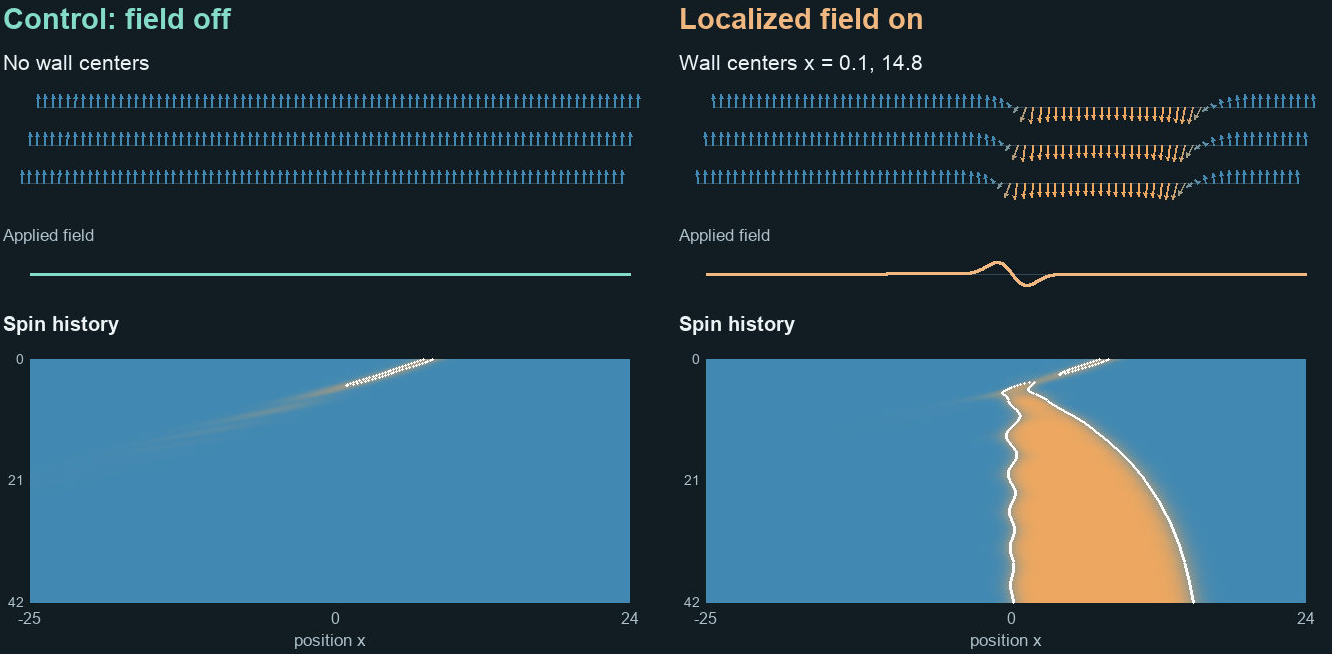}{Breakup at \(t=42\). The growing gold band on the right is the reversed domain. Its left edge oscillates at the defect and its right edge travels away.}
By \(t=42\), one wall has reached \(+14.81\) and the second is near \(+0.11\). The coarser grid gives the same two positions to two decimal places. The damping reduces the motion at the defect, leaving a wall there. With both ends fixed at \(+\hat{\mathbf z}\), the reversed domain still requires two sign changes in \(S_z\). The film therefore demonstrates escape of one wall and relaxation of a pinned remnant. In the control the dressed breather loses its longitudinal reversal; by \(t=7\) its spin profile has no \(S_z=0\) crossing. Small transverse oscillations can persist after the crossings disappear.

The separation of the two magnetic walls recalls the breather breakup that
E.~V.~Gurovich and I first described for a distributed Josephson junction
in 1987~\cite[Sec.~3]{r7}. There, a pinned Abrikosov vortex can split a
sine--Gordon breather into a fluxon and an antifluxon. In the present spin
chain the localized magnetic field separates the two walls of the incident
breather, leaving one near the defect as the other travels away.

\section*{Conclusions}
The GLM reconstruction gives a direct route from a magnetic perturbation
to a wall impulse or a change of breather phase. For the single wall,
the localized field enters through two weighted averages across the
wall width. The resulting two equations account for capture and reflection.
With a weak magnon packet, the correction at a point defect also depends
on the phase of the packet at the wall crossing.

For a pair, the force on each pole samples the full two-pole spin.
Changing one residue distinguishes the spiral and neutral couples even
when their initial canonical coordinates coincide. The finite-pole
approximation is most useful while the retained poles describe the
observed texture. Following a dressed breather through breakup in
scattering coordinates would require evolving the continuous data and
identifying the outgoing poles.

\paragraph{Ancillary material.}
The Mathematica notebook \texttt{Mikhalev\_LL\_calculations.nb} contains
the reconstruction, first-order dressing calculation, and consistency
checks. The accompanying files \texttt{solve.py} and \texttt{check.py}
reproduce the finite-pole trajectories and their resolution comparison
with Python and NumPy~2. The canonical reconstruction and the five
spin-lattice comparison films are supplied as separate MP4 files.

\section*{Acknowledgements}
I thank Professors B. A. Dubrovin and V. A. Marchenko for discussions and the referees for their helpful comments.

\end{document}